\documentclass[11pt,letterpaper]{article}
\usepackage[T1]{fontenc}
\usepackage{lmodern}
\usepackage[margin=1in]{geometry}
\usepackage{mathtools,amssymb,amsthm}
\usepackage{booktabs,tabularx}
\usepackage{microtype}
\usepackage{tikz}
\usetikzlibrary{positioning,calc,arrows.meta}
\usepackage{hyperref}
\hypersetup{colorlinks=true,linkcolor=blue,citecolor=blue,urlcolor=blue}
\newtheorem{theorem}{Theorem}[section]
\newtheorem{lemma}[theorem]{Lemma}

\newcommand{\E}{\mathbb{E}}
\newcommand{\ALG}{\mathrm{ALG}}
\newcommand{\OPT}{\mathrm{OPT}}
\newcommand{\Var}{\operatorname{Var}}
\newcommand{\TSM}{\textsc{Two-Suggested Matching}}
\newcommand{\SM}{\textsc{Suggested Matching}}
\newcommand{\Greedy}{\textsc{Greedy}}

\title{Edge-weighted Online Matching with KIID Edge Arrivals}
\author{Yilong Feng \and Haolong Li \and Xiaowei Wu}
\date{\today}

\begin{document}
\maketitle

\begin{abstract}
In online matching with known independent and identically distributed edge arrivals, a type graph (which is not necessarily bipartite) is given offline, and matching opportunities arrive as independent samples from its edges. Feng, Li, and Wu (EC 2026) studied the case of integral edge arrival rates and proposed a $0.6342$-competitive algorithm for the unweighted setting. In this work, we consider the edge-weighted setting and present a $0.6928$-competitive algorithm. A key ingredient of our algorithm is computing maximum-weight matchings in two sampled subgraphs and restricting online decisions to their union.
\end{abstract}

\newpage

\section{Introduction}
\label{sec:introduction}

Online matching has been studied extensively since the seminal work of Karp, Vazirani, and Vazirani~\cite{conf/stoc/KarpVV90}.
In the classical model, one side of a bipartite graph is given offline, while vertices on the other side arrive online.
Upon each arrival, an algorithm must immediately decide whether and how to match the new vertex.
Their randomized algorithm \textsc{Ranking} achieves the
optimal competitive ratio of $1-1/e$ under adversarial arrivals~\cite{conf/stoc/KarpVV90}.
The model has a natural application to online advertising: advertisers are the offline vertices, and arriving advertising opportunities are the online vertices \cite{journals/fttcs/Mehta13}.
The assumption of adversarial arrivals does not use information available from historical data.
To incorporate this information, Feldman, Mehta, Mirrokni, and Muthukrishnan~\cite{conf/focs/FeldmanMMM09} introduced \emph{online stochastic matching}.
Each online vertex is an independent sample from a known distribution over vertex types.
This is the \emph{known independent and identically distributed (KIID)} model.
Their algorithm achieves a competitive ratio above $1-1/e$ under \emph{integral arrival rates}, where the expected
number of appearances of each type is an integer~\cite{conf/focs/FeldmanMMM09}.
Subsequent work developed improved algorithms for integral and general arrival rates, and for weighted variants \cite{conf/esa/BahmaniK10,journals/mor/ManshadiGS12,journals/mor/JailletL14,journals/algorithmica/BrubachSSX20a,conf/stoc/0002SY22}.

Vertex arrivals do not capture every matching market.
Consider a rental platform with a fixed set of tenants and landlords.
A feasible rental opportunity between a particular pair may arise after a viewing or a negotiation.
In this setting, the opportunity is an edge, rather than a new vertex.
Accepting it commits both participants.
Similarly, in a resource-sharing application, a request may require two particular resources that must both remain available.
These examples motivate an edge-arrival model in which the vertices are given offline and pair-specific opportunities arrive over time.
Feng, Li, and Wu~\cite{journals/corr/abs-2606-16537} introduced the KIID edge-arrival model for unweighted matching.
The input is a known type-graph $G(V,E)$, which need not be bipartite.
In each of $m$ rounds, an edge arrives and independently samples its type from a known distribution over $E$.
On each arrival, the algorithm must decide whether to select the edge, subject to both endpoints being unmatched.
Under integral arrival rates, they gave tight competitive ratios of $1/2$ for \Greedy{} and $1-1/e$ for \SM{}.
They then combined these algorithms in two stages to obtain a ratio of $0.6342$.
We study the same arrival model with arbitrary nonnegative edge weights.
A weight may represent the revenue or value of a successful match.
Our benchmark is the expected weight of a maximum-weight matching in the realized graph.
The weighted extension creates an additional difficulty: a guarantee on the number of selected edges is not enough, because most of the value may be concentrated on an edge that the algorithm rarely selects.

\subsection{Our Results}
\label{sec:results}
A natural starting point is \SM.
Compute a maximum-weight matching $M^*$ of the type-graph and accept each edge in $M^*$ upon its first arrival.
Feng, Li, and Wu~\cite{journals/corr/abs-2606-16537} observed that the $1-1/e$ guarantee of \SM{} extends to the edge-weighted setting under integral arrival rates:
There is no contention among edges in $M^*$, and each of them appears (and gets matched) with probability at least $1-(1-1/m)^m\geq 1-1/e$.
They explicitly asked whether a better ratio is possible for the edge-weighted setting.

\begin{center}
\emph{Can we beat $1-1/e$ for edge-weighted matching with KIID edge arrivals?}
\end{center}

We answer this question affirmatively.
\begin{theorem}
\label{thm:main}
For edge-weighted online matching with KIID edge arrivals under integral arrival rates, there is a $0.6767$-competitive algorithm.
\end{theorem}

This also improves the competitive ratio for unweighted
matching from $0.6342$~\cite{journals/corr/abs-2606-16537}
to $0.6767$.

We propose an algorithm that uses two sampled matchings instead of a single maximum-weight matching of the type-graph.
Following the terminology in \cite{conf/focs/FeldmanMMM09}, we call it \TSM{}.
Before the arrivals, we sample two realized graphs and compute a maximum-weight matching in each graph.
Both sampled matchings have expected weight equal to the offline benchmark.
During the online phase, we consider only edges in their union.

Even if we sample the two graphs independently and simply run \Greedy{} on the union of the two matchings, we obtain a guarantee of $0.6326>1-1/e$.
We improve the ratio to $0.6767$ by correlating the two samples and modifying \Greedy{} on certain paths in the union.
The algorithm does not require solving an LP.
In Section~\ref{app:extension}, we further improve the ratio to $0.6928$ by combining a refinement of \TSM{} with an algorithm based on a fractional matching LP.

\subsection{Our Techniques}
\label{sec:techniques}

By splitting each edge type of arrival rate $k$ into $k$ parallel copies of unit rate, we may assume that the $m$ arrivals are uniform draws from $m$ edge types.
Let $M_1$ and $M_2$ be the sampled matchings.
A sampled edge is \emph{common} if it belongs to both matchings and \emph{exclusive} if it belongs to exactly one.
Every connected component of $M_1\cup M_2$ is an alternating path or an alternating cycle, except that a common edge in $M_1\cap M_2$ forms a component by itself.
Hence every exclusive edge is adjacent to at most two exclusive edges, both from the opposite matching.
This structure allows us to prove a separate acceptance guarantee for every sampled edge, which is sufficient for arbitrary weights.

A common edge is selected whenever it arrives, with probability $p_m=1-(1-1/m)^m$.
Suppose that for any fixed $M_1$ and $M_2$, every exclusive edge is selected with probability at least $r$.
Summing these probabilities with their weights gives
\begin{equation*}
    \E[\ALG]\ge 2r\cdot\E[\OPT] - (2r-p_m)\cdot\E[w(M_1\cap M_2)].
\end{equation*}
Observe that whenever $2r>p_m$, we can benefit from reducing $w(M_1\cap M_2)$.

\paragraph{Correlated sampling.}
To reduce the intersection, we couple the edge sets $A$ and $B$ from which $M_1$ and $M_2$ are computed.
We first sample two independent arrival sequences, and let $K_1$ and $K_2$ be the numbers of distinct edges in each sequence.
We then take the first $K_1$ and last $K_2$ edges of a single uniformly random permutation of $E$ to form $A$ and $B$, respectively.
This preserves both marginal distributions and gives $|A\cap B|=\max\{0,K_1+K_2-m\}$.
Conditional on the sizes, their intersection is the smallest possible.
A small intersection of $A$ and $B$ does not immediately imply a small \emph{weighted} intersection of their maximum-weight matchings.
Nevertheless, we show that
\begin{equation*}
    \E[w(M_1\cap M_2)]\leq \frac{\E[|A\cap B|]}{\E[|A|]}\cdot\E[\OPT].
\end{equation*}
Conditional on $A$, every edge of $A$ is equally likely to belong to $B$.
This probability is nondecreasing in $|A|$, whereas the expected optimum weight per sampled edge is nonincreasing.
The latter follows by deleting a uniformly random edge from $A$.
Applying Chebyshev's sum inequality with weights $k\cdot\Pr[|A|=k]$ gives the desired bound.
For large $m$, $\E[|A\cap B|]/\E[|A|]$ is approximately $0.632$ under independent sampling and $0.418$ under our correlated sampling.

\paragraph{Modifying Greedy on paths.}
\Greedy{} on $M_1\cup M_2$ does not serve all exclusive edges equally.
On a three-edge path, for example, the middle edge is selected only when it arrives before both boundary edges.
To give the middle edge a better chance of being selected, we discard both boundary edges with probability $1/5$ before the arrivals.
On every longer path, we artificially merge its two endpoints into a single vertex.
This makes the path equivalent to a cycle, where all edges are symmetric.
To bound the selection probability of an edge $e$ on a cycle, consider the path obtained by removing $e$.
When $e$ first arrives, it is selected if and only if neither boundary edge of this path has been selected.
We derive a recurrence for the probability that neither boundary edge of a path has been selected by a given time.
Together with a direct analysis of paths of length at most three, we obtain $r=0.3544$, further yielding a competitive ratio of $0.6767$.

\subsection{Other Related Work}
\label{sec:related}

\paragraph{KIID vertex arrivals.}
For edge-weighted matching under integral arrival rates, Haeupler, Mirrokni, and Zadimoghaddam~\cite{conf/wine/HaeuplerMZ11} obtained a competitive ratio of $0.667$, which was later improved to $0.705$ \cite{journals/algorithmica/BrubachSSX20a}.
Under general arrival rates, Yan~\cite{conf/soda/Yan24} was the first to beat $1-1/e$, achieving a ratio of $0.645$.
The ratio was then improved to $0.650$~\cite{conf/wine/QiuFZW23} and $0.662$~\cite{conf/icalp/Yan26}.
For vertex-weighted matching, Xu~\cite{journals/corr/abs-2503-15399} and Huang, Shu, and Yan~\cite{conf/stoc/0002SY22} obtained $0.7341$ and $0.716$ under integral and general arrival rates, respectively.
For unweighted matching under general arrival rates,
Chierichetti, Giacchini, Panconesi, and Vattani~\cite{conf/icalp/ChierichettiGPV25} established an upper bound of $1-e/e^{e}\approx 0.8206$.
D{\"u}tting, Feldman, and Molina~\cite{journals/corr/abs-2610-19866} recently matched this bound.

\paragraph{Other edge-arrival models.}
For unweighted online matching with adversarial edge arrivals, Gamlath, Kapralov, Maggiori, Svensson, and Wajc~\cite{conf/focs/GamlathKMSW19} showed that no randomized algorithm can be better than $1/2$.
When edges arrive in a uniformly random order,
Guruganesh and Singla~\cite{conf/ipco/GuruganeshS17} first surpassed $1/2$, and Feng, Li, and Yang~\cite{journals/corr/abs-2611-13571} recently improved the ratio to $0.5445$.
For edge-weighted matching in the random-order model, Ezra, Feldman, Gravin, and Tang~\cite{journals/mor/EzraFGT25} gave a $1/4$-competitive algorithm.
Gravin, Tang, and Wang~\cite{conf/icalp/GravinTW21} studied a model where edges are independently realized with known probabilities in an adversarial order, and obtained a ratio of $0.503$ on bipartite graphs.
Other related problems include prophet matching \cite{journals/mor/EzraFGT22} and online contention resolution schemes (OCRS) \cite{journals/siamcomp/FeldmanSZ21,journals/mor/EzraFGT22,journals/mor/PollnerRSW24,conf/sigecom/MaMN24,journals/mor/BrubachGMS25,journals/ior/MacRuryMG25}.
For broader accounts of online matching, see
\cite{journals/fttcs/Mehta13,journals/sigecom/HuangTW24}.

\section{Preliminaries}
\label{sec:preliminaries}
We are given a finite loopless type-graph $G=\left( V,E \right)$, which may be a multigraph. Each edge type $e$ has weight $w_e\ge0$ and positive integral arrival rate $m_e$. There are $m=\sum_{e\in E}m_e$ online rounds. In each round, an edge of type $e$ arrives with probability $m_e/m$, independently of the other rounds. Its acceptance must be decided immediately and irrevocably. The accepted edges must form a matching.
We use $\ALG$ for the weight accepted by the algorithm and $\OPT$ for the maximum matching weight in the realized graph. Repeated occurrences of one edge type do not create additional matching capacity. The competitive ratio is the infimum of $\E\!\left[\ALG\right]/\E\!\left[\OPT\right]$ over all online instances.
For $F\subseteq E$, write $w\left(F\right)=\sum_{e\in F}w_e$. 

By replacing each edge $e$ by $m_e$ distinct parallel copies of weight $w_e$ and assigning each arrival of $e$ to one of its copies uniformly, we can assume without loss of generality that $E$ contains exactly $m$ distinct unit-rate edge types, and each of the $m$ arrivals is a uniform draw from $E$. Parallel edges remain distinct elements of $E$. We define $p_m=1-\left(1-\frac{1}{m}\right)^m$.
This is the probability that a specified edge appears. In particular, $p_m>1-1/e$. 
The \emph{realized-edge set} is the set of distinct edge types that appear in the $m$ draws. Conditional on its size, the realized-edge set is uniform among all subsets of that size. Notice that the appearances of different edges are not independent, since the total number of draws is fixed.

\section{Beating \texorpdfstring{$1-1/e$}{}: A Simple Warm-up Analysis}
\label{sec:warmup}

We first give a simple algorithm that already beats $1-1/e$. Besides serving as a warm-up, this section introduces several important ingredients that will be reused later.

\paragraph{Independent matching samples.}
Before the real arrivals, independently simulate two arrival sequences of length $m$. Let $A$ and $B$ be the sets of distinct edges appearing in the two sequences, respectively. Let $M_1\subseteq A$ and $M_2\subseteq B$ be maximum-weight matchings. Then
\begin{equation}
\label{eq:sampled-optima}
\E\!\left[w(M_1)\right]=\E\!\left[w(M_2)\right]=\E\!\left[\OPT\right].
\end{equation}
During the online phase, reject every edge outside $M_1\cup M_2$. For an arriving edge in $M_1\cup M_2$, select it if both endpoints are unmatched.
An edge is \emph{common} if it belongs to $M_1\cap M_2$, and \emph{exclusive} if it belongs to exactly one matching. A common edge is isolated in $M_1\cup M_2$. Since $M_1$ and $M_2$ are matchings, every other connected component of $M_1\cup M_2$ is an alternating path or an even alternating cycle. Write $P_\ell$ and $C_\ell$ for an alternating path and an alternating cycle containing $\ell$ sampled edges. Two distinct parallel sampled edges can be treated as a $P_2$ or $C_2$, and will be handled separately: selecting either edge makes the other infeasible. Every exclusive edge is adjacent to at most two other sampled edges, one at each endpoint.

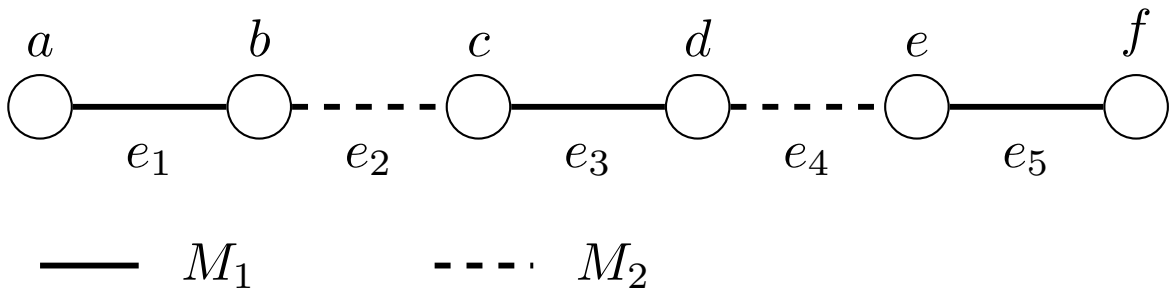
\begin{figure}[htbp]
\centering
\begin{tikzpicture}[x=1.45cm,y=1cm,
  physical/.style={circle,draw,fill=white,inner sep=0pt,minimum size=4.2mm},
  every node/.style={font=\small}]
\foreach \i/\name in {0/a,1/b,2/c,3/d,4/e,5/f}{
 \node[physical] (v\i) at (\i,0.7) {}; \node[above=2mm] at (v\i) {$\name$};}
\foreach \i/\j/\k in {0/1/1,2/3/3,4/5/5}
 \draw[line width=1.1pt] (v\i)--node[below=1mm]{$e_{\k}$}(v\j);
\foreach \i/\j/\k in {1/2/2,3/4/4}
 \draw[dashed,line width=1.1pt] (v\i)--node[below=1mm]{$e_{\k}$}(v\j);
\draw[line width=1.1pt] (0,-.35)--(.45,-.35);\node[anchor=west] at (.55,-.35) {$M_1$};
\draw[dashed,line width=1.1pt] (1.8,-.35)--(2.25,-.35);\node[anchor=west] at (2.35,-.35) {$M_2$};
\end{tikzpicture}
\caption{An alternating path $P_5$ in $M_1\cup M_2$, where $M_1=\left\{e_1,e_3,e_5\right\}$ and $M_2=\left\{e_2,e_4\right\}$.}
\label{fig:alternating-path}
\end{figure}

The next lemma turns edge selection probabilities into a weighted guarantee.

\begin{lemma}
\label{lem:accounting}
Suppose that, given any matchings $M_1,M_2$, each common edge is selected with probability $p_m$ and each exclusive edge with probability at least $r$. Then
\begin{equation*}
\E\!\left[\ALG\right]\ge 2 r\cdot\E\!\left[\OPT\right]
-\left(2 r-p_m\right)\cdot\E\!\left[w\left(M_1\cap M_2\right)\right].
\end{equation*}
In particular, if $p_m\ge2 r$, the competitive ratio is at least $2 r$.
\end{lemma}
\begin{proof}
For fixed $M_1,M_2$, summing the individual selection probabilities gives
\begin{align*}
\E\!\left[\ALG\mid M_1,M_2\right]
&\ge r\cdot w\left(M_1\setminus M_2\right)+r\cdot w\left(M_2\setminus M_1\right)
 +p_m\cdot w\left(M_1\cap M_2\right)\\
&=r\cdot\left(w(M_1)+w(M_2)\right)
 -\left(2 r-p_m\right)\cdot w\left(M_1\cap M_2\right).
\end{align*}
Taking expectations yields the main statement. When $p_m\ge2 r$, the intersection term is nonnegative after its sign is included, and may be discarded.
\end{proof}

It is convenient to analyze greedy by giving every edge type an independent rate-one Poisson arrival process and running the process until time one.

\begin{lemma}
\label{lem:transfer}
Fix $M_1,M_2$ and run greedy on $M_1\cup M_2$. The probability of selecting any specified edge in $m$ uniform draws is at least its probability of being selected by time one under independent rate-one Poisson arrival processes.
\end{lemma}
\begin{proof}
Run greedy on an infinite sequence of independent uniform draws. 
Fix an arbitrary edge $e$ and let $a_j$ be the probability that the edge has been selected after $j$ draws. The increment is
\begin{equation*}
 a_{j+1}-a_j=\frac{1}{m}\cdot\Pr\!\left[\text{both endpoints of $e$ are unmatched after }j\text{ draws}\right].
\end{equation*}
The increments (on the RHS) are nonnegative and nonincreasing in $j$, and the piecewise-linear interpolation of $a_j$ is concave.
The superposition of the $m$ rate-one arrival processes has a Poisson number $N$ of arrivals, with $\E\!\left[N\right]=m$. Conditional on $N=j$, the ordered edges are $j$ independent uniform draws from $E$. Thus, the Poisson-process selection probability is $\E\!\left[a_N\right]$. Applying Jensen's inequality, we have $\E\!\left[a_N\right]\le a_{\E\!\left[N\right]}=a_m$.
\end{proof}

Fix an exclusive edge with $d\le2$ adjacent sampled edges. It is certainly selected if none of the adjacent sampled edges has arrived when the edge arrives for the first time. Hence
\begin{equation*}
 \Pr\!\left[\text{selected}\right]
 \ge\int_0^1 e^{-t}\cdot e^{-d\cdot t}\,dt
 \ge\int_0^1 e^{-3\cdot t}\,dt
 =\frac{1-e^{-3}}{3}.
\end{equation*}
Here $e^{-t}\,dt$ is the edge's first-arrival density, while $e^{-d\cdot t}$ is the probability that all adjacent sampled edges have not arrived.

\begin{theorem}
\label{thm:warmup}
The algorithm above has a competitive ratio of at least $0.6326$.
\end{theorem}
\begin{proof}
Set $r=\left(1-e^{-3}\right)/3$ and let $x_e$ be the probability that a sampled maximum-weight matching contains $e$. Then $x_e\le p_m$ and $\sum_{e\in E}w_e\cdot x_e=\E\!\left[\OPT\right]$.
By independence of the two samples, we have
\begin{equation*}
 \E\!\left[w\left(M_1\cap M_2\right)\right]
 =\sum_{e\in E}w_e\cdot x_e^2
 \le p_m\cdot\E\!\left[\OPT\right].
\end{equation*}
Apply Lemma~\ref{lem:accounting}. If $p_m = 1-(1-1/m)^m\ge2 r \approx 0.6335$, the ratio is already at least $0.6326$. Otherwise, apply the upper bound on $\E\!\left[w\left(M_1\cap M_2\right)\right]$, we obtain
\begin{equation*}
 \frac{\E\!\left[\ALG\right]}{\E\!\left[\OPT\right]}
 \ge p_m^2+2 r\cdot\left(1-p_m\right)
 \geq \left(1-\frac{1}{e}\right)^2 + \frac{2}{3}\cdot \left(1-\frac{1}{e^3}\right)\cdot \frac{1}{e} > 0.6326,
\end{equation*}
where the second inequality holds because the function $p^2+2 r\cdot\left(1-p\right)$ is increasing for $p\ge1-1/e$.
\end{proof}

\paragraph{Improvements.}
The above analysis is very loose in two places. 
First, independent sampling can make $M_1$ and $M_2$ overlap substantially.
We used $p_m\cdot\E\!\left[\OPT\right]$ to upper bound the weight of this overlap, which causes a major loss in the final ratio after applying Lemma~\ref{lem:accounting}.
A key observation is that while we need both $\E\!\left[w(M_1)\right] = \E\!\left[\OPT\right]$ and $\E\!\left[w(M_2)\right] = \E\!\left[\OPT\right]$, independence is not used in the analysis.
Therefore, in Section~\ref{sec:sampling}, we devise a new sampling process, which ensures that $w(M_1)$ and $w(M_2)$ still follow the same distribution as $\OPT$, but they are highly correlated.
This allows us to establish a better upper bound on $\E\!\left[w\left(M_1\cap M_2\right)\right]$, and thus improve the ratio.
Second, the lower bound of $(1-e^{-3})/3$ only accounts for the probability that the edge being considered arrives earlier than all its $d$ adjacent sampled edges, and we use the worst case of $d=2$.
Notice that the greedy acceptance rule treats different positions on an alternating path unevenly: a boundary edge is more likely to be accepted as it has fewer conflicting edges.
In Section~\ref{sec:selector}, we introduce a pruning procedure that helps balance these probabilities.
We also impose additional availability constraints on long paths to further improve the acceptance probability of the sampled edges.

\section{Correlated Sampling}
\label{sec:sampling}

As discussed, independent sampling can make the two matchings overlap heavily, and the independence property is not needed. 
In this section, we introduce a new sampling procedure that correlates the two realized edge sets without changing either marginal distribution.

\paragraph{Sampling.}
The construction has three steps, all performed before the real arrivals.
\begin{enumerate}
\item Independently sample two sequences of $m$ uniform draws from $E$. Let $K_1,K_2$ be their numbers of distinct edge types. Retain only these two sizes.
\item Independently sample a uniformly random permutation $\pi$ of $E$, and set
\begin{equation*}
 A=\left\{\pi_1,\ldots,\pi_{K_1}\right\},\qquad
 B=\left\{\pi_{m-K_2+1},\ldots,\pi_m\right\}.
\end{equation*}
\item Compute maximum-weight matchings $M_1\subseteq A$ and $M_2\subseteq B$.
\end{enumerate}
Each realized edge set is uniform conditional on its size, and its size has exactly the real occupancy distribution. Thus both realized edge sets have the correct distribution, and~\eqref{eq:sampled-optima} continues to hold. Conditional on the sizes, we have $|A\cap B|=\max\left\{0,K_1+K_2-m\right\}$.
This is the smallest possible intersection of sets with these two sizes.

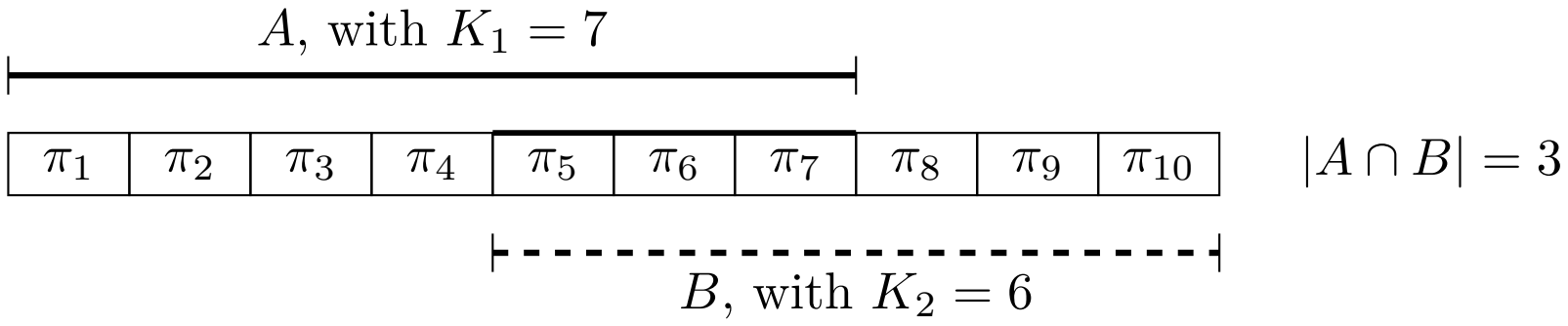
\begin{figure}[htbp]
\centering
\begin{tikzpicture}[x=.82cm,y=.65cm,every node/.style={font=\small}]
\foreach \i in {1,...,10}{
 \draw (\i-.5,0) rectangle (\i+.5,.65);
 \node at (\i,.325) {$\pi_{\i}$};
}
\draw[line width=1.2pt] (.5,1.25)--(7.5,1.25);
\draw (.5,1.05)--(.5,1.45);\draw (7.5,1.05)--(7.5,1.45);
\node[above] at (4,1.25) {$A$, with $K_1=7$};
\draw[dashed,line width=1.2pt] (4.5,-.6)--(10.5,-.6);
\draw (4.5,-.8)--(4.5,-.4);\draw (10.5,-.8)--(10.5,-.4);
\node[below] at (7.5,-.6) {$B$, with $K_2=6$};
\draw[line width=1.1pt] (4.5,.65)--(7.5,.65);
\node[anchor=west,align=left] at (11,.35) {$|A\cap B|=3$};
\end{tikzpicture}
\caption{The two correlated realized edge sets when $m=10$. Their sizes are independent, but they use opposite ends of the same permutation. If $K_1+K_2\leq m$, the two sets are disjoint.}
\label{fig:realized-sets}
\end{figure}

For instance, Figure~\ref{fig:realized-sets} has $K_1=7$ and $K_2=6$, so exactly three edges belong to both realized edge sets. If both sizes were four, the two sets would be disjoint. 

\smallskip

We next show why the small intersection count is useful even with unequal weights. The key is to compare optimum weight \emph{per available edge}, rather than optimum weight alone.

\begin{lemma}
\label{lem:weighted-sampling}
For the above construction of correlated sampling, we have
\begin{equation*}
\E\!\left[w\left(M_1\cap M_2\right)\right]
 \le\frac{\E\!\left[|A\cap B|\right]}{\E\!\left[|A|\right]}
 \cdot\E\!\left[w(M_1)\right].
\end{equation*}
\end{lemma}
\begin{proof}
Let $f\!\left(k\right)$ be the expected maximum matching weight in a uniform $k$-subset of $E$. Delete a uniformly random edge from a uniform $\left(k+1\right)$-subset. The remaining set is a uniform $k$-subset. Fix a maximum-weight matching before deletion. Each of its edges survives with probability $k/\left(k+1\right)$, and its surviving edges remain a matching. Consequently,
\begin{equation*}
f\!\left(k\right)\ge\frac{k}{k+1}\cdot f\!\left(k+1\right),\qquad
 \frac{f\!\left(k\right)}{k}\ge\frac{f\!\left(k+1\right)}{k+1}.
\end{equation*}
Thus, the expected optimum weight per edge is nonincreasing.

Conditional on $A$ and $K_2$, every edge of $A$ is equally likely to belong to $B$. Since exactly $\max\left\{0,|A|+K_2-m\right\}$ edges of $A$ belong to $B$, a specified edge of $A$ is in $B$ with probability $\frac{1}{|A|}\cdot \max\left\{0,|A|+K_2-m\right\}$.
Since $M_1$ is determined by $A$ and $M_2\subseteq B$, the conditional expected weight of $M_1\cap M_2$ is at most this fraction times $w(M_1)$. Define, within this proof,
\begin{equation*}
 q(k)=\E\!\left[\max\left\{0,\frac{k+K_2-m}{k}\right\}\right].
\end{equation*}
The independence of $K_2$ from $A$ implies $\E\!\left[w\left(M_1\cap M_2\right)\right]
 \le\E\!\left[f\!\left(K_1\right)\cdot q\!\left(K_1\right)\right]$.

Note that $q\!\left(k\right)$ is nondecreasing because for every fixed $K_2\le m$, the expression inside the maximum is nondecreasing in $k$.
If $f(k)$ is nonincreasing in $k$, then we could apply Chebyshev's sum inequality and upper bound $\E\!\left[f\!\left(K_1\right)\cdot q\!\left(K_1\right)\right]$ by $\E\!\left[f\!\left(K_1\right)\right] \cdot \E\!\left[q\!\left(K_1\right)\right]$.
However, we have only established that $f(k)/k$ is nonincreasing in $k$.
To account for the extra factor $k$, we introduce a size-biased random variable $K$, which satisfies
\begin{equation*}
 \Pr\!\left[K=k\right]=\frac{k\cdot\Pr\!\left[K_1=k\right]}{\E\!\left[K_1\right]}.
\end{equation*}
By Chebyshev's sum inequality for oppositely monotone functions, we have
\begin{equation*}
 \E\!\left[\frac{f\!\left(K\right)}{K}\cdot q\!\left(K\right)\right]
 \le\E\!\left[\frac{f\!\left(K\right)}{K}\right]\cdot\E\!\left[q\!\left(K\right)\right].
\end{equation*}
Substituting the size-biased probabilities into the last inequality, we obtain
\begin{equation*}
 \E\!\left[f\!\left(K_1\right)\cdot q\!\left(K_1\right)\right]
 = \E\!\left[K_1\right] \cdot \E\!\left[\frac{f\!\left(K\right)}{K}\cdot q\!\left(K\right)\right]
 \le\E\!\left[f\!\left(K_1\right)\right]\cdot
 \frac{\E\!\left[K_1\cdot q\!\left(K_1\right)\right]}{\E\!\left[K_1\right]}.
\end{equation*}
Here $\E\!\left[f\!\left(K_1\right)\right]=\E\!\left[w(M_1)\right]$ and
$\E\!\left[K_1\cdot q\!\left(K_1\right)\right]=\E\!\left[|A\cap B|\right]$, which prove the lemma.
\end{proof}

Since $|A\cap B|=\max\left\{0,K_1+K_2-m\right\}$ and $\E[K_1]=\E[K_2]=m p_m$, we have
\begin{align*}
 \E\!\left[|A\cap B|\right]
 & = \E\!\left[ K_1+K_2-m+\max\left\{0,m-K_1-K_2\right\} \right] \\
 & = m\cdot\left(2\cdot p_m-1\right)
 +\E\!\left[\max\left\{0,m-K_1-K_2\right\}\right].
\end{align*}
The last term measures the unused space between the two realized edge sets when their sizes sum to less than $m$. We bound it using only the variance of an ordinary occupancy count.

\begin{lemma}
\label{lem:variance}
If $K$ is the number of distinct edges in $m$ uniform draws from $E$, then
\begin{equation*}
 \Var(K)\le m\cdot\left(1-p_m\right)\cdot\left(2\cdot p_m-1\right).
\end{equation*}
\end{lemma}
\begin{proof}
For $m=1$ the variance is zero. Assume $m\ge2$. 
Every edge is missing in the sampled edges with probability $1-p_m$.
For every fixed pair of edges, they are both missing with probability $\left(1-2/m\right)^m$. 
Summing the variances and covariances of the missing-edge indicators gives
\begin{equation*}
 \frac{\Var(K)}{m}
 =\left(1-p_m\right)+\left(m-1\right)\cdot\left(1-\frac{2}{m}\right)^m
 -m\cdot\left(1-p_m\right)^2.
\end{equation*}

Recall that $p_m = 1-(1-1/m)^m$.
Then we have
\begin{equation*}
 \frac{\left(1-2/m\right)^m}{\left(1-p_m\right)^2}
 =\left(1-\frac{1}{\left(m-1\right)^2}\right)^m
 \le\frac{m-1}{m}\cdot\left(1-\frac{1}{\left(m-1\right)^2}\right)=\frac{m-2}{m-1},
\end{equation*}
where the inequality follows from Bernoulli's inequality.
Substituting this upper bound into the expression for $\Var(K)/m$ yields the claimed bound.
\end{proof}

\begin{lemma}
\label{lem:overlap}
The correlated sampling ensures that
\begin{equation*}
\E\!\left[w\!\left(M_1\cap M_2\right)\right]
 \le\left(2-\frac{1}{p_m}+\frac{1-p_m}{2 m\cdot p_m}\right)
 \cdot\E\!\left[\OPT\right].
\end{equation*}
\end{lemma}
\begin{proof}
For any real $z$ and $a>0$, we have $\max\left\{0,-z\right\}\le\frac{\left(z-a\right)^2}{4\cdot a}$.
Apply this with
$z=K_1+K_2-m$ and $a=m\cdot\left(2\cdot p_m-1\right)=\E\!\left[z\right]>0$.
Since $K_1$ and $K_2$ are independent, Lemma~\ref{lem:variance} implies
\begin{equation*}
 \E\!\left[\max\left\{0,m-K_1-K_2\right\}\right]
 \le\frac{2\cdot\Var\left(K_1\right)}{4\cdot m\cdot\left(2\cdot p_m-1\right)}
 \le\frac{1-p_m}{2}.
\end{equation*}
Finally, applying Lemma~\ref{lem:weighted-sampling} with $\E\!\left[w(M_1)\right]=\E\!\left[\OPT\right]$, $\E\!\left[ |A| \right] = m\cdot p_m$, and the upper bound on $\E\!\left[|A\cap B|\right]$ yields the lemma.
\end{proof}

This completes the sampling analysis. Lemma~\ref{lem:overlap} bounds the expected intersection weight in Lemma~\ref{lem:accounting}. The remaining thing is to bound the selection probability of each exclusive edge.

\section{Pruning Before Greedy}
\label{sec:selector}

We now improve the second loss identified at the end of Section~\ref{sec:warmup}. The sampled matchings are fixed throughout this section.
In contrast to the algorithm in Section~\ref{sec:warmup}, we first prune or restrict a few alternating components before running greedy.

\subsection{Availability and Preprocessing}
\label{sec:preprocessing}

Our algorithm may artificially mark a vertex that has not been matched yet as unavailable, and exclude it from all future matching decisions.
We distinguish being \emph{matched} from being \emph{unavailable}. A vertex is matched only when it is an endpoint of an edge selected by the algorithm. A vertex is unavailable if it is matched or has been artificially marked unavailable. An edge is \emph{active} when both of its endpoints are available.

For a boundary edge of an alternating path, its \emph{boundary vertex} is the endpoint incident to no other edge of that path. We use the following preprocessing shown in Table~\ref{tab:preprocessing} before the real arrivals. In the special $P_3$ branch, marking the two boundary vertices unavailable disables the two boundary edges while leaving the middle edge active, with no conflicting edges. 
For a longer path, we impose one additional availability rule: selecting either boundary edge artificially marks the boundary vertex at the opposite end unavailable.\footnote{One can equivalently interpret the artificial marking as gluing the two boundary vertices of the path and making it an artificial cycle.}
This only removes possible selections and therefore preserves matching feasibility.

\begin{table}[htbp]
\centering
\renewcommand{\arraystretch}{1.2}
\begin{tabularx}{\linewidth}{@{}p{.26\linewidth}X@{}}
\toprule
Initial component & Preprocessing \\
\midrule
Common edge; $P_1$ or $P_2$ & Make no change. \\
$P_3$ & With probability $4/5$, make no change. With probability $1/5$, mark the two boundary vertices unavailable before the arrivals. \\
Every path $P_\ell$ with $\ell\ge4$ & Selecting either boundary edge artificially marks the boundary vertex at the opposite end unavailable. \\
Actual even cycle & Make no change. \\
\bottomrule
\end{tabularx}
\caption{Preprocessing for \TSM.}
\label{tab:preprocessing}
\end{table}

On every arrival, reject edges outside $M_1\cup M_2$. For an edge in $M_1\cup M_2$, select it if it is active. Its two endpoints then become matched and hence unavailable, and any artificial availability rule triggered by this selection is also applied. Unavailable vertices never become available again.
We emphasize that preprocessing is applied only once, to the alternating components present before the real arrivals. It is not applied again to smaller paths created during the greedy process. For example, if selecting an edge breaks an initial $P_6$ into shorter remaining pieces, we do not preprocess those new pieces. Thus, after the initial random preprocessing is fixed, the online algorithm follows one fixed rule throughout the arrival sequence. 

\paragraph{Remark on the pruning rules.}
The middle of an unchanged $P_3$ has Poisson-arrival acceptance probability $\left(1-e^{-3}\right)/3$. 
Keeping only the middle with probability $1/5$ corrects this imbalance. 
The artificial marking of boundary vertices of longer paths serves the same purpose.
Selecting either boundary edge makes the boundary vertex at the other end unavailable. Under this rule, greedy behaves exactly as it would on a cycle of the same length. By symmetry, all edges have the same selection probability, which we bound from below in Section~\ref{sec:cycles}.

\subsection{Selection Probabilities on the Short Paths}
\label{sec:short}

After preprocessing, the only alternating paths whose two ends are not artificially linked are $P_1$, $P_2$, and $P_3$. We analyze these cases directly under independent rate-one Poisson arrival processes up to time one. Lemma~\ref{lem:transfer} then gives the same lower bounds for the actual $m$ KIID arrivals.

For $P_1$, the edge is selected whenever it appears, so its Poisson-arrival selection probability is $1-1/e \approx 0.6321$.
For $P_2$, either edge is selected if it arrives before the other one. Hence its selection probability is $\int_0^1 e^{-2\cdot t}\,dt = \frac{1-e^{-2}}{2} \approx 0.4323$.
This also covers two distinct parallel sampled edges.

\paragraph{The three-edge path.}
Consider a path $P_3$ with edges $e_1, e_2$ and $e_3$, where $e_2$ is the middle edge.
We first consider edge $e_1$.
Conditional on $e_1$ having its first arrival at time $t$, the middle edge $e_2$ has been selected before time $t$ with probability $\int_0^t e^{-2s}\,ds$ because it must arrive at some time $s<t$ before $e_3$.
Therefore, $e_1$ is selected with probability
\begin{equation*}
 \int_0^1 e^{-t}\cdot
 \left(1-\int_0^t e^{-2\cdot s}\,ds\right)\,dt
 =\frac{1-e^{-1}}{2}+\frac{1-e^{-3}}{6} \approx 0.4744.
\end{equation*}
The same analysis applies to $e_3$ by symmetry.
Recall that the boundary edge is disabled with probability $1/5$. Therefore, each boundary edge is selected with probability
\begin{equation*}
 \frac{4}{5}\cdot
 \left(\frac{1-e^{-1}}{2}+\frac{1-e^{-3}}{6}\right)
 > 0.3795.
\end{equation*}
For the middle edge $e_2$, if the boundary edges are disabled, then it is selected whenever it appears.
Otherwise, it is selected exactly when it is the first of the three edges to arrive by time one. This has probability $\left(1-e^{-3}\right)/3$. Its selection probability is therefore
\begin{equation*}
 \frac{4}{15}\cdot\left(1-e^{-3}\right)
 +\frac{1}{5}\cdot\left(1-e^{-1}\right)
 > 0.3798.
\end{equation*}

\subsection{Selection Probabilities on (Artificial) Cycles}
\label{sec:cycles}

After preprocessing, no unlinked path longer than $P_3$ remains.
Paths of arbitrary length appear here only as auxiliary objects in the analysis.
In particular, consider a fixed edge on a cycle and condition on its first arrival at time $t$.
Before this arrival, we may temporarily remove the fixed edge, and the remaining edges form a path.
The fixed edge is selectable at time $t$ exactly when neither boundary edge of this residual path has been selected before time $t$.

Let $H_\ell\left(t\right)$ be the probability that both boundary edges of $P_\ell$ remain unselected up to time $t$ under independent rate-one Poisson arrival processes.
For $P_1$, the two boundary edges coincide, and hence $H_1\left(t\right)=e^{-t}$.
For $\ell\ge2$, consider which boundary edge of $P_\ell$ is selected first.
Suppose that the left boundary edge has its first arrival at time $s$.
For this edge to be selected before the right boundary edge, both boundary edges of the residual $P_{\ell-1}$ must still be unselected at time $s$.
The first condition ensures that the arriving boundary edge still has an available endpoint, while the second ensures that the opposite boundary edge has not already been selected.
By symmetry, the two choices of the first boundary edge have equal probabilities.
Therefore
\begin{equation}
\label{eq:two-boundary-edge-recurrence}
 H_\ell\left(t\right)
 =
 1-2\cdot\int_0^t e^{-s}\cdot H_{\ell-1}\left(s\right)\,ds
 \qquad\text{for }\ell\ge2.
\end{equation}

The same argument gives the selection probability of an edge on $C_\ell$.
Condition on the fixed edge having its first arrival at time $s$.
After removing the fixed edge, the remaining edges form $P_{\ell-1}$, and the fixed edge is selectable exactly when both boundary edges of this path are still unselected.
Hence its probability of being selected by time $t$ is $\int_0^t e^{-s}\cdot H_{\ell-1}\left(s\right)\,ds$.

The same recurrences apply to a long alternating path under the artificial availability rule from Section~\ref{sec:preprocessing}.
Selecting either boundary edge makes the boundary vertex at the opposite end unavailable.
Thus, from the viewpoint of which sampled edges can subsequently be selected, the resulting dependencies are identical to those on a cycle.

\begin{lemma}
\label{lem:cycles}
Every edge in an (artificial) cycle of length at least four has selection probability greater than $0.3544$ by time one.
\end{lemma}
\begin{proof}
We claim that $H_4\left(t\right) \le H_\ell\left(t\right) \le H_3\left(t\right)$ for every $\ell \ge 3$ and $t\ge 0$.

For the first few values, it is convenient to write $x=1-e^{-t}$.
Since $dx=e^{-t}\,dt$, recurrence~\eqref{eq:two-boundary-edge-recurrence} becomes $H_\ell = 1-2\cdot\int_0^x H_{\ell-1}\,du$.
Starting from $H_1=1-x$, successive integration gives
\begin{align*}
 H_3 & = 1-2\cdot x+2\cdot x^2-\frac{2}{3}\cdot x^3,\\
 H_4 & = 1-2\cdot x+2\cdot x^2-\frac{4}{3}\cdot x^3+\frac{1}{3}\cdot x^4,\\
 H_5 & = 1-2\cdot x+2\cdot x^2-\frac{4}{3}\cdot x^3
 +\frac{2}{3}\cdot x^4-\frac{2}{15}\cdot x^5.
\end{align*}
Hence
\begin{equation*}
 H_3-H_4
 = \frac{x^3}{3}\cdot\left(2-x\right)\ge 0
\quad \text{ and } \quad
 H_3-H_5
 = \frac{2\cdot x^3}{3}\cdot\left(1-x\right)
 +\frac{2\cdot x^5}{15}\ge0,
\end{equation*}
where $0\le x<1$.
We now prove the claim by induction on $\ell$.
The case $\ell=3$ follows from $H_4\le H_3$.
Suppose $H_4\left(t\right) \le H_\ell\left(t\right) \le H_3\left(t\right)$ for every $t\ge 0$.
Using recurrence~\eqref{eq:two-boundary-edge-recurrence}, and noting that $e^{-s}\ge0$, we obtain
\begin{align*}
 H_{\ell+1}\left(t\right)
 &= 1-2\cdot\int_0^t e^{-s}\cdot H_\ell\left(s\right)\,ds
 \ge 1-2\cdot\int_0^t e^{-s}\cdot H_3\left(s\right)\,ds
 = H_4\left(t\right),\\
 H_{\ell+1}\left(t\right)
 &\le 1-2\cdot\int_0^t e^{-s}\cdot H_4\left(s\right)\,ds
 = H_5\left(t\right) \le H_3\left(t\right).
\end{align*}
Therefore $H_4\left(t\right) \le H_{\ell+1}\left(t\right) \le
 H_3\left(t\right)$, which completes the induction.

Now consider any (artificial) cycle of length $\ell\ge4$ and a fixed edge.
Before the fixed edge first arrives, remove it from the component.
The remaining sampled edges form $P_{\ell-1}$ and the fixed edge is selected by time one with probability $\int_0^1 e^{-t}\cdot H_{\ell-1}\left(t\right)\,dt$.
Since $\ell-1\ge3$, the selection probability of the fixed edge is at least
\begin{equation*}
 \int_0^1 e^{-t}\cdot H_4\left(t\right)\,dt
 = \frac{2}{5}-\frac{e^{-2}}{3}-\frac{e^{-5}}{15}
 >  0.3544. \qedhere
\end{equation*}
\end{proof}

\subsection{Proof of the Main Theorem}
\label{sec:final}

We first summarize the local analysis above.

\begin{lemma}
\label{lem:selection}
For every fixed pair of sampled matchings, the rules in Table~\ref{tab:preprocessing} select each common edge with probability $p_m$ and each exclusive edge with probability at least $r=0.3544$.
\end{lemma}
\begin{proof}
A common edge is isolated and is selected exactly when it appears.
Every exclusive alternating component is covered by the short-path
analysis or Lemma~\ref{lem:cycles}. These give the stated lower bound
under the Poisson-arrival process. For each fixed preprocessing outcome,
Lemma~\ref{lem:transfer} transfers the same lower bound to the $m$
uniform draws. Averaging over the preprocessing randomness proves the
claim.
\end{proof}

We now combine this selection guarantee with the correlated-sampling
bound from Section~\ref{sec:sampling}.

Recall that \TSM{} samples two realized edge sets as in Section~\ref{sec:sampling}, computes their maximum-weight matchings, and preprocesses the edges using Table~\ref{tab:preprocessing}.

\begin{proof}[Proof of Theorem~\ref{thm:main}]
Assume $\E\!\left[\OPT\right]>0$ and set $r=0.3544$. 
For $m\leq 2$, we have $p_m\ge 2 r$.
Lemma~\ref{lem:accounting} gives a ratio of at least $2 r=0.7088>0.6767$. Otherwise, Lemma~\ref{lem:overlap} and~\ref{lem:selection} give
\begin{align}
\frac{\E\!\left[\ALG\right]}{\E\!\left[\OPT\right]}
&\ge2 r-\left(2 r-p_m\right)\cdot
 \left(2-\frac{1}{p_m}+\frac{1-p_m}{2 m\cdot p_m}\right)\notag\\
&=2\cdot p_m-1-2 r+\frac{2 r}{p_m}
 -\frac{\left(2 r-p_m\right)\cdot\left(1-p_m\right)}{2 m\cdot p_m}.
\label{eq:final-ratio}
\end{align}
For every $m\ge3$, we have
\begin{equation*}
    p_m = 1 - \left(1-\frac{1}{m}\right)^m 
    > 1 - \frac{1}{e} \cdot \frac{1}{e^{1/\left(2 m\right)}}
    > 1-\frac{1}{e} + \frac{1}{6 m},
\end{equation*}
where the first inequality follows from the inequality $\log\left(1-y\right)<-y-y^2/2$ for $0<y<1$, and the second inequality follows from $e^{-1/(2m)} \le 1-1/(2m)+(1/(2m))^2/2$.

The right side of~\eqref{eq:final-ratio} is increasing in $p_m \in (1-1/e, 2r)$. Substituting the lower bound on $p_m$ shows that it exceeds $0.6767$ for every $m\ge3$. This proves the theorem for every finite horizon. The unit-rate reduction in Section~\ref{sec:preliminaries} restores arbitrary positive integral rates.
\end{proof}

\section{Improving the Ratio to 0.6928}
\label{app:extension}

So far, we have obtained the $0.6767$ ratio by combining a bound on the weighted intersection of $M_1$ and $M_2$ with a lower bound on the selection probability of every exclusive edge. We keep this framework and strengthen both parts.

First, we correlate the two realized-edge sets so that $A\cup B=E$. Using this covering property, we bound the weighted intersection against a simple fractional-matching benchmark. Second, for odd alternating paths, we refine the artificial availability rule so that the edges behave like an even cycle. Finally, we combine the resulting two-matching algorithm with an auxiliary algorithm based on the fractional benchmark.

\begin{theorem}
\label{thm:extension}
For edge-weighted online matching with KIID edge arrivals and positive integral arrival rates, there is an algorithm satisfying
\begin{equation*}
 \E\!\left[\ALG\right]\ge 0.6928\cdot\E\!\left[\OPT\right].
\end{equation*}
This guarantee holds for every finite arrival horizon and for general loopless multigraphs.
\end{theorem}

Throughout this section, we set $p = 1 - 1/e$.

\subsection{A Fractional Benchmark and an Auxiliary Algorithm}
\label{app:extension-baseline}

Consider the degree-constrained fractional-matching benchmark
\begin{equation*}
 W=\max\left\{
 \sum_{e\in E}w_e\cdot x_e :
 x_e\ge 0 \ \forall e\in E,\quad
 \sum_{e\ni v}x_e\le 1 \ \forall v\in V
 \right\}.
\end{equation*}
Since every realized matching is feasible for this LP, we have $W\ge\E\!\left[\OPT\right]$. Note that we impose only the degree constraints, without the odd-set constraints of the matching polytope.

We use the standard half-integrality structure of this LP and include the short proof for completeness. At an extreme optimum, every connected component formed by edges with positive LP value is either a single edge of value $1$ or an odd cycle with value $1/2$ on every edge. Indeed, if an edge has value $1$, no other incident edge can have positive value. After removing all such edges, consider a connected component with $n'$ vertices and $m'$ positive-LP edges. At an extreme point, the columns of the incidence matrix restricted to the tight vertex constraints must be linearly independent; otherwise, we can perturb the solution in two opposite directions along a nonzero null vector while keeping it feasible. Hence $m'$ is at most the number of tight vertex constraints. A tree has $m'=n'-1$ and at least two slack leaves, which is impossible. Thus the component contains a cycle, so $m'\ge n'$. We therefore have $m'=n'$, every vertex constraint is tight, and the component has no leaf, which means it is a cycle. On an even cycle, we can add and subtract a small constant alternately along the cycle, contradicting extremality. On an odd cycle, the tight degree equations force every edge value to be $1/2$.

We define the auxiliary algorithm to run ordinary greedy on the edges with positive LP value.

\begin{lemma}
\label{lem:extension-baseline}
The auxiliary algorithm achieves expected reward at least $p\cdot W$.
\end{lemma}
\begin{proof}
An edge with LP value $1$ is isolated among the positive-LP edges, so we select it whenever it appears, with probability $p_m\ge p$.
Now consider an edge on an odd cycle, which has exactly two adjacent positive-LP edges. By the three-edge Poisson-arrival calculation in Section~\ref{sec:warmup} and Lemma~\ref{lem:transfer}, we select this edge with probability at least $(1-e^{-3})/3 > p/2$. Since it contributes $w_e/2$ to $W$, its expected reward is at least $p$ times its fractional contribution. Summing over all components of the extreme optimum completes the proof.
\end{proof}

\subsection{Correlating the Realized-Edge Sets to Cover Every Edge}
\label{app:extension-coupling}

We now replace the independent realized-edge-set sizes from Section~\ref{sec:sampling} with a coupled construction. We start two vacancy counters at $u=v=m$. In each of $m$ auxiliary steps, we draw a fresh uniform integer $Z\in\{1,\ldots,m\}$. Using the counter values at the start of the step, we decrease $u$ by $1$ if $Z\le u$, and decrease $v$ by $1$ if $Z>m-v$.

After the last step, we sample an independent uniformly random permutation of $E$. We let the first $u$ edges in the permutation be missing from $A$, and the next $v$ edges be missing from $B$. We then compute maximum-weight matchings $M_1\subseteq A$ and $M_2\subseteq B$. Throughout this appendix, we break ties between maximum-weight matchings using one fixed deterministic order on all matchings, and all auxiliary randomness is independent of the real arrivals.

\begin{lemma}
\label{lem:extension-coupling}
The construction above is feasible, each of $A$ and $B$ has the distribution of the realized-edge set of a real arrival sequence, and $A\cup B=E$. Conditional on the final values of $u$ and $v$, every ordered pair of disjoint missing sets of these sizes is equally likely. In particular,
\begin{equation*}
 \Pr\!\left[e\in A\cap B\right]=2p_m-1
 \qquad \forall e\in E.
\end{equation*}
\end{lemma}
\begin{proof}
In the first auxiliary step, both counters decrease, so their sum becomes $2m-2$. Whenever $u+v\ge m$, the two decrement ranges cover all values of $Z$, so at least one counter decreases. Once $u+v$ falls below $m$, it never increases. If it never fell below $m$ before the final step, the total decrease over the $m$ steps would be at least $2+(m-1)=m+1$. Thus the final values satisfy $u+v\le m-1$, so we can choose the two missing sets disjointly.

Each counter separately follows the ordinary vacancy-count distribution: when its current value is $h$, it decreases with probability $h/m$, matching the number of unseen edges after another uniform draw from $E$. Conditional on its size, the missing-edge set of a real arrival sequence is uniform. By using a uniformly random permutation, we ensure that both $A$ and $B$ have the correct marginal distribution.

Conditional on $u$ and $v$, every ordered pair of disjoint missing sets of sizes $u$ and $v$ is equally likely because the permutation is uniform. Since the two missing sets are disjoint, we have $A\cup B=E$. Finally, each edge belongs to $A$ with probability $p_m$ and to $B$ with probability $p_m$. Since $A\cup B=E$, we obtain by inclusion--exclusion that
\begin{equation*}
 \Pr\!\left[e\in A\cap B\right]
 =\Pr\!\left[e\in A\right]+\Pr\!\left[e\in B\right]-1
 =2p_m-1.
 \qedhere
\end{equation*}
\end{proof}

\subsection{A Vertexwise Bound on the Weighted Intersection}
\label{app:extension-overlap}

We now apply the covering property $A\cup B=E$ at each vertex. After conditioning on all edges not incident to a vertex, the maximum-weight matching in each realized-edge set ranks the incident edges according to a fixed preference order. In the next lemma, we bound the probability that the two rankings pick the same edge.

\begin{lemma}
\label{lem:extension-orders}
Let $D$ be a set of $d\ge 1$ edges with two fixed strict preference orders, each of which may also prefer leaving the vertex unmatched. Suppose we color the edges of $D$ uniformly subject to having $a$ edges in $A\setminus B$, $b$ edges in $B\setminus A$, and $s$ edges in $A\cap B$, where $a+b+s=d$. Each order chooses its most preferred edge in the corresponding realized-edge set, unless leaving the vertex unmatched is preferred to every such edge. Then
\begin{equation*}
 \Pr\!\left[\text{the two orders choose the same edge}\right]\le\frac{s}{d}.
\end{equation*}
\end{lemma}
\begin{proof}
We may assume $s\ge 1$, as the claim is trivial when $s=0$. If an edge $e$ is ranked above another edge $e'$ in both orders, then $e'$ cannot be chosen by both orders: since $A\cup B=E$, the edge $e$ belongs to at least one of $A$ and $B$.

Let $e_1,\ldots,e_k$ be the edges not dominated in both orders, listed from best to worst in the first order. Their order in the second list is then reversed. If both orders choose $e_i$, then $e_i$ must lie in $A\cap B$, every earlier edge $e_1,\ldots,e_{i-1}$ must lie in $B\setminus A$, and every later edge $e_{i+1},\ldots,e_k$ must lie in $A\setminus B$. Ignoring the remaining edges and the option of leaving the vertex unmatched can only increase this probability.
For nonnegative integers $z$ and $j$, write $(z)_j=z(z-1)\cdots(z-j+1)$, with $(z)_0=1$ and $(z)_j=0$ for $j>z$. The necessary coloring for $e_i$ occurs with probability
\begin{equation*}
 \frac{s}{d}\cdot
 \frac{(b)_{i-1}\cdot (a)_{k-i}}{\left(d-1\right)_{k-1}}.
\end{equation*}
Summing over $i=1,\ldots,k$, we obtain
\begin{align*}
 \Pr\!\left[\text{the two orders choose the same edge}\right]
 &\le\frac{s}{d}\cdot
 \frac{\sum_{i=1}^k (b)_{i-1}\cdot (a)_{k-i}}{\left(d-1\right)_{k-1}}\\
 &\le\frac{s}{d}\cdot
 \frac{\sum_{j=0}^{k-1}\binom{k-1}{j}\cdot (b)_j\cdot (a)_{k-1-j}}{\left(d-1\right)_{k-1}}\\
 &=\frac{s}{d}\cdot
 \frac{\left(a+b\right)_{k-1}}{\left(d-1\right)_{k-1}}
 \le\frac{s}{d}.
\end{align*}
Here, the equality holds because we count ordered lists of $k-1$ distinct edges according to which positions are filled from the set of size $b$. In the last inequality, we use $a+b=d-s\le d-1$.
\end{proof}

\begin{lemma}
\label{lem:extension-overlap}
The sampled matchings from Section~\ref{app:extension-coupling} satisfy
\begin{equation*}
 \Pr\!\left[v\text{ is incident to }M_1\cap M_2\right]
 \le 2p_m-1
 \qquad \forall v\in V.
\end{equation*}
Consequently,
\begin{equation*}
 \E\!\left[w\left(M_1\cap M_2\right)\right]
 \le\left(2p_m-1\right)\cdot W.
\end{equation*}
\end{lemma}
\begin{proof}
The first claim is trivial for an isolated vertex, so fix a vertex $v$ with $d\ge 1$ incident edges and let $D$ be this set. We condition on the final vacancy counts and on membership in $A$ and $B$ of all edges outside $D$. By Lemma~\ref{lem:extension-coupling}, the edges of $D$ are uniformly colored with fixed counts $a$, $b$, and $s$ in $A\setminus B$, $B\setminus A$, and $A\cap B$.

Consider one of the two realized-edge sets. For each incident edge $e=vu$, the best matching containing $e$ consists of $e$ together with the best matching among the conditioned nonincident edges after removing $u$ and $v$. Under the conditioning, this is a fixed option, and the best matching leaving $v$ unmatched is another fixed option. We rank these options by total weight and break ties with our fixed deterministic order. This gives a strict preference order over $D$ and the option to leave $v$ unmatched, independent of which other incident edges belong to the realized-edge set.

By Lemma~\ref{lem:extension-orders}, we obtain conditionally that $\Pr[v\text{ is incident to }M_1\cap M_2]\le s/d$. Taking expectations over the conditioning, we have
\begin{equation*}
 \Pr\!\left[v\text{ is incident to }M_1\cap M_2\right]
 \le\frac{\E\!\left[\left|D\cap A\cap B\right|\right]}{d}
 =2p_m-1.
\end{equation*}

We now translate this vertexwise bound into a weighted bound. Define
\begin{equation*}
 y_e=\frac{\Pr\!\left[e\in M_1\cap M_2\right]}{2p_m-1}
 \qquad \forall e\in E.
\end{equation*}
Then we have
\begin{equation*}
 \sum_{e\ni v}y_e
 =\frac{\Pr\!\left[v\text{ is incident to }M_1\cap M_2\right]}{2p_m-1}
 \le 1
 \qquad \forall v\in V.
\end{equation*}
Hence $(y_e)_{e\in E}$ is feasible for the LP defining $W$, and we conclude that
\begin{equation*}
 \frac{\E\!\left[w\left(M_1\cap M_2\right)\right]}{2p_m-1}
 =\sum_{e\in E}w_e\cdot y_e
 \le W. \qedhere
\end{equation*}
\end{proof}

\subsection{Improving the Selection Rule on Odd Paths}
\label{app:extension-selector}

We retain the preprocessing rules in Table~\ref{tab:preprocessing}, except for an initial odd path $P_\ell$ with $5\le\ell<m$. Since this path contains fewer than $m$ unit-rate edges, we choose an edge $f\in E$ outside $P_\ell$ and use arrivals of $f$ as a virtual availability trigger for the path.

We start with the trigger enabled, and disable it if either boundary edge of $P_\ell$ is selected. If $f$ arrives while the trigger is enabled, we mark both boundary vertices of $P_\ell$ unavailable and disable the trigger. We still process $f$ as usual regardless of whether the trigger fires; the trigger earns no reward and affects only the two boundary vertices of $P_\ell$. As a result, the edges of $P_\ell$ become unavailable in the same way as on an even cycle of length $\ell+1$. We fix all artificial availability rules and the choice of $f$ before the real arrivals.

Although the same edge of $E$ may appear in another component or serve as a trigger elsewhere, this dependence does not affect feasibility or the marginal analysis of a fixed component. After conditioning on all preprocessing choices, vertices can only lose availability. We can therefore apply the proof of Lemma~\ref{lem:transfer} to each component, replacing ``both endpoints are unmatched'' with ``both endpoints are available.'' Note that we do not introduce any extra arrivals or independent Poisson processes.

\begin{lemma}
\label{lem:extension-selection}
Conditional on any fixed sampled matchings, the modified selection rule selects every common edge with probability $p_m$ and every exclusive edge with probability at least $(1-e^{-2p})/2>r$, where $r = 0.358773$.
\end{lemma}
\begin{proof}
Common edges remain isolated and are selected with probability $p_m$. For exclusive edges, we use the cyclic-availability recurrence from Section~\ref{sec:cycles} and set $x=1-e^{-t}$. By iterating~\eqref{eq:two-boundary-edge-recurrence}, we obtain
\begin{equation*}
 H_\ell(t)
 =\sum_{j=0}^{\ell-1}\frac{\left(-2\right)^j\cdot x^j}{j!}
 +\frac{\left(-1\right)^\ell\cdot 2^{\ell-1}\cdot x^\ell}{\ell!}.
\end{equation*}
Let $c_\ell(t)$ be the probability that a fixed edge in a cyclic availability pattern of length $\ell$ is selected by time $t$. By the calculation in Section~\ref{sec:cycles}, we have $c_\ell(t)=\int_0^t e^{-s}\cdot H_{\ell-1}(s)\,ds$. Substituting $u=1-e^{-s}$, we obtain
\begin{equation}
\label{eq:extension-cycle}
 c_\ell(t)
 =\sum_{j=1}^{\ell-1}\frac{\left(-1\right)^{j-1}\cdot 2^{j-1}\cdot x^j}{j!}
 +\frac{\left(-1\right)^{\ell-1}\cdot 2^{\ell-2}\cdot x^\ell}{\ell!}.
\end{equation}

First, suppose that $\ell\ge 4$ is even. Comparing~\eqref{eq:extension-cycle} with the alternating series for $(1-e^{-2x})/2$, we obtain
\begin{equation*}
 c_\ell(t)-\frac{1-e^{-2x}}{2}
 \ge\frac{2^{\ell-2}\cdot x^\ell}{\ell!}
 \cdot\left(1-\frac{4x}{\ell+1}\right)>0
 \qquad \forall x\in\left(0,1\right).
\end{equation*}
Evaluating at $t=1$ gives $x=p$. We thus cover every actual even cycle, every even path with the artificial boundary-vertex rule, and every odd path with a virtual trigger. Moreover, for $P_1$, $P_2$, and the corrected $P_3$, the selection probabilities from Section~\ref{sec:short} all exceed $(1-e^{-2p})/2$, so no further modification is needed for short paths.

It remains to handle an odd path $P_m$ with $m\ge 5$. Here no edge lies outside the component to serve as a virtual trigger, so Table~\ref{tab:preprocessing} gives $P_m$ the same cyclic availability pattern as $C_m$. We show directly that the exact $m$-draw process achieves the desired lower bound.

For odd $m$, we expand the Poisson-process selection probability as $c_m(t)=\sum_{j=0}^m d_j\cdot e^{-jt}$. From~\eqref{eq:extension-cycle} and the recurrence for $H$, we obtain
\begin{equation*}
 d_j=-\frac{2^{j-1}}{j!}\cdot\lim_{t\to\infty}H_{m-j}(t)\le 0
 \qquad \forall j\in\left\{1,\ldots,m-1\right\},
\end{equation*}
together with $d_m=-2^{m-2}/m!<0$. In particular, we have $-d_1=\lim_{t\to\infty}H_{m-1}(t)$.

Let $a_k$ be the selection probability of a fixed edge after $k$ uniform draws from $E$. Applying the Poissonization from Lemma~\ref{lem:transfer} up to time $t$, we obtain
\begin{equation*}
 e^{-mt}\cdot\sum_{k=0}^\infty a_k\cdot\frac{\left(mt\right)^k}{k!}
 =c_m(t)
 =\sum_{j=0}^m d_j\cdot e^{-jt}.
\end{equation*}
Multiplying by $e^{mt}$ and matching the coefficients of $t^k$ gives
\begin{equation*}
 a_k=\sum_{j=0}^m d_j\cdot\left(1-\frac{j}{m}\right)^k
 \qquad \forall k\ge 0.
\end{equation*}
For $m=5$, direct substitution yields $a_5=1169/3125=0.37408$, which already exceeds $(1-e^{-2p})/2$.

Now assume that $m\ge 7$ is odd. Since $d_j\le 0$ and $(1-j/m)^m\le e^{-j}$ for all $j\ge 1$, we keep only the $j=1$ term to obtain
\begin{equation*}
 a_m-c_m(1)
 \ge\left(\lim_{t\to\infty}H_{m-1}(t)\right)\cdot\left(p_m-p\right).
\end{equation*}
For every even $k\ge 6$, our explicit formula for $H$ gives
\begin{equation*}
 \lim_{t\to\infty}H_{k+2}(t)-\lim_{t\to\infty}H_k(t)
 =\frac{2^{k-1}}{k!}\cdot\frac{k-2}{k+2}>0.
\end{equation*}
Since $\lim_{t\to\infty}H_6(t)=1/9$, we have $\lim_{t\to\infty}H_{m-1}(t)\ge 1/9$. From the finite-horizon estimate in the proof of Theorem~\ref{thm:main}, we also have $p_m-p>1/(6m)$, and therefore $a_m-c_m(1)>1/(54m)$.

On the other hand, since $m$ is odd and $p<2/3$, we use the alternating series to obtain
\begin{equation*}
 \frac{1-e^{-2p}}{2}-c_m(1)
 \le\frac{2^{m-2}\cdot p^m}{m!}
 <\frac{\left(4/3\right)^m}{4\cdot m!}
 <\frac{1}{54m}.
\end{equation*}
We can verify the last inequality at $m=7$ by direct calculation, and it continues to hold as $m$ increases because the ratio between consecutive terms on the left is $4/(3(m+1))$, which is smaller than the ratio $m/(m+1)$ on the right. Combining the two bounds gives $a_m>(1-e^{-2p})/2$, completing the proof.
\end{proof}

\subsection{Combining the Two Algorithms}
\label{app:extension-combination}

Let $\ALG_{\mathrm{two}}$ denote the two-matching algorithm with the coupled realized-edge sets and the modified availability rules above, and let $r=0.358773$. We first lower bound its expected reward.

If $p_m\ge 2r$, we obtain from Lemma~\ref{lem:accounting} that $\E[\ALG_{\mathrm{two}}]\ge 2r\cdot\E[\OPT]$. If $p_m<2r$, we obtain from Lemmas~\ref{lem:accounting}, \ref{lem:extension-overlap}, and~\ref{lem:extension-selection} that
\begin{equation*}
 \E\!\left[\ALG_{\mathrm{two}}\right]
 \ge 2r\cdot\E\!\left[\OPT\right]
 -\left(2r-p_m\right)\cdot\left(2p_m-1\right)\cdot W.
\end{equation*}
Note that the function $(2r-z)(2z-1)$ is decreasing for $z\ge p$, because its derivative is $4r+1-4z<0$ (as $p>r+1/4$). Since $p_m\ge p$ and $1/2<p<2r$, we obtain in both cases that
\begin{equation*}
 \E\!\left[\ALG_{\mathrm{two}}\right]
 \ge 2r\cdot\E\!\left[\OPT\right]
 -\left(2r-p\right)\cdot\left(2p-1\right)\cdot W.
\end{equation*}

Before the real arrivals, we run the auxiliary algorithm with probability $q=0.0345$ and run $\ALG_{\mathrm{two}}$ with probability $1-q$. Each branch uses all $m$ arrivals without splitting the time horizon.

\begin{proof}[Proof of Theorem~\ref{thm:extension}]
Combining Lemma~\ref{lem:extension-baseline} with the lower bound on $\E[\ALG_{\mathrm{two}}]$ above, we obtain
\begin{equation*}
 \E\!\left[\ALG\right]
 \ge 2r\left(1-q\right)\cdot\E\!\left[\OPT\right]
 +\left(qp-\left(1-q\right)\left(2r-p\right)\left(2p-1\right)\right)\cdot W.
\end{equation*}
For $p=1-1/e$, $r=0.358773$, and $q=0.0345$, the coefficient of $W$ is
\begin{equation*}
 qp-\left(1-q\right)\left(2r-p\right)\left(2p-1\right)
 =0.00001401\ldots>0.
\end{equation*}
Since $W\ge\E[\OPT]$, the competitive ratio is at least
\begin{equation*}
 2r\left(1-q\right)+qp-\left(1-q\right)\left(2r-p\right)\left(2p-1\right)
 =0.692804673762\ldots>0.6928.
\end{equation*}
This proves the theorem for every finite horizon, and we recover arbitrary positive integral arrival rates via the unit-rate reduction in Section~\ref{sec:preliminaries}.
\end{proof}

Our extended algorithm uses maximum-weight matchings, one degree-constrained fractional-matching LP, and the sampling and availability rules above, so it runs in polynomial time in the expanded unit-rate instance.

\section*{Declaration for the Use of AI}
We used OpenAI's ChatGPT to assist with the mathematical analysis and the writing and formatting of the manuscript.
Due to the recent culture of accelerated early posting, we have only been able to carefully polish part of the proofs. A better-organized version will be posted soon.

\newpage
\bibliographystyle{alpha}
\bibliography{ref}

\end{document}